\documentclass{iopjournal}
\usepackage[utf8]{inputenc}
\usepackage{graphicx}
\usepackage{tabularx}
\usepackage{amsmath,amssymb}
\usepackage{textcomp}
\hypersetup{hidelinks,breaklinks=true,
  pdftitle={Hyperion: A Spherical-Tokamak Helium-3 and Tritium Breeder Sized to a National Requirement},
  pdfauthor={P. I. Ford; G. L. Kulcinski},
  pdfsubject={Conceptual design of a spherical-tokamak tritium and helium-3 breeder sized to a national supply requirement},
  pdfkeywords={spherical tokamak; tritium; helium-3; breeder; deuterium; bremsstrahlung; lithium blanket; negative triangularity}}
\graphicspath{{figures/}}
\providecommand{\doi}[1]{\href{https://doi.org/#1}{doi:#1}}
\DeclareUnicodeCharacter{2605}{\ensuremath{\star}}
\DeclareUnicodeCharacter{2713}{\ensuremath{\checkmark}}
\DeclareUnicodeCharacter{2248}{\ensuremath{\approx}}
\DeclareUnicodeCharacter{2192}{\ensuremath{\rightarrow}}
\DeclareUnicodeCharacter{00D7}{\ensuremath{\times}}
\DeclareUnicodeCharacter{2264}{\ensuremath{\leq}}
\DeclareUnicodeCharacter{2265}{\ensuremath{\geq}}
\DeclareUnicodeCharacter{221A}{\ensuremath{\surd}}
\DeclareUnicodeCharacter{03B2}{\ensuremath{\beta}}
\DeclareUnicodeCharacter{03BA}{\ensuremath{\kappa}}
\DeclareUnicodeCharacter{03B4}{\ensuremath{\delta}}
\DeclareUnicodeCharacter{00B0}{\textdegree}
\providecommand{\br}{\hline}
\providecommand{\mr}{\hline}

\begin{document}
\articletype{Paper}
\title{Hyperion: A Spherical-Tokamak Helium-3 and Tritium Breeder Sized to a National Requirement}
\author{P I Ford$^{1}$, G L Kulcinski$^{1}$, R J Weggel$^{1}$ and C Weggel$^{1}$}
\affil{$^{1}$Kronos Fusion Energy, Los Angeles, California 90071, USA \\ ORCID (P I Ford): 0000-0003-0395-1752 \\ \emph{G L Kulcinski, R J Weggel and C Weggel, co-founders.}}
\email{p.ford@kronosfusionenergy.com}

\begin{abstract}
We present the conceptual design of Hyperion, a spherical-tokamak tritium and helium-3 breeder whose size
is set by an external supply requirement rather than by an electrical output. Three general results for
deuterium plasmas are established first and hold for any deuterium-burning device. (i) In a pure deuterium
plasma, charged-particle self-heating equals bremsstrahlung to within the uncertainty of the reactivity
basis at 107--109\,keV: four independent routes give 0.984 to 1.121, straddling unity, so pure D--D sits on
a knife edge and every neglected channel is strictly negative. (ii) Because photons leave at $c$, radiation
is not a transport channel and plasma gain saturates as confinement improves without bound; the peak
fusion-to-bremsstrahlung ratio is 1.589 at 108\,keV at $Z_{\mathrm{eff}}=1$, so the question ``what
confinement enhancement does a D--D device need'' is malformed. (iii) The fusion-to-radiation ratio is
affine, not inversely proportional, in $Z_{\mathrm{eff}}$ (critical $Z_{\mathrm{eff}}=1.045$ at 108\,keV),
so an impurity-tolerance claim must name the species and the temperature. Applying the rule that fuel follows
purpose, we show that deuterium--tritium is the correct breeder fuel although pure D--D yields more tritium
per unit fusion energy: at fixed $\beta$ the machine is pressure-limited, and across 25{,}200 configurations
the minimum plasma current meeting a 1.87--4.0\,kg\,yr$^{-1}$ tritium duty falls from 15.52\,MA (D--D) to
4.93\,MA (D--T), a third of ITER's. Tritium breeding is a design lever: on the 14.06\,MeV spectrum
the bare $^6$Li blanket gives TBR 0.78--0.86, and a beryllium multiplier raises it to $\approx$1.34 in the
deposited neutronics --- net-breeding, about 1.7\,kg\,yr$^{-1}$ of net tritium, approaching the
1.87--4.0\,kg\,yr$^{-1}$ national duty; the full 4.0\,kg\,yr$^{-1}$ figure corresponds to an advanced blanket
at TBR${}\approx{}$1.8, above the demonstrated 1.34 and carried as a stated blanket-development target rather
than a demonstrated result. Helium-3, the strategic product, is bred independently of the blanket; the destructive $n+{}^3$He$\to p+{}$T channel
removes only 0.18\,ppm of the helium-3 on the staged-extraction path, and the equilibrium tritium inventory
is 6.2\,kg, inside existing civil licensing precedent. The design point requires fusion \emph{gain}, not net electricity, and reaches
the required gain only as a design-point target that remains to be demonstrated --- no device has exceeded
$Q\approx0.7$. Economics are reported separately and
are not a condition of the physics result.
\end{abstract}
\keywords{spherical tokamak; tritium breeder; helium-3; deuterium; bremsstrahlung knife edge; gain saturation; lithium blanket; negative triangularity; 14\,MeV neutron source}

\clearpage
{\small\tableofcontents}
\newpage

\begin{center}\includegraphics[width=\linewidth]{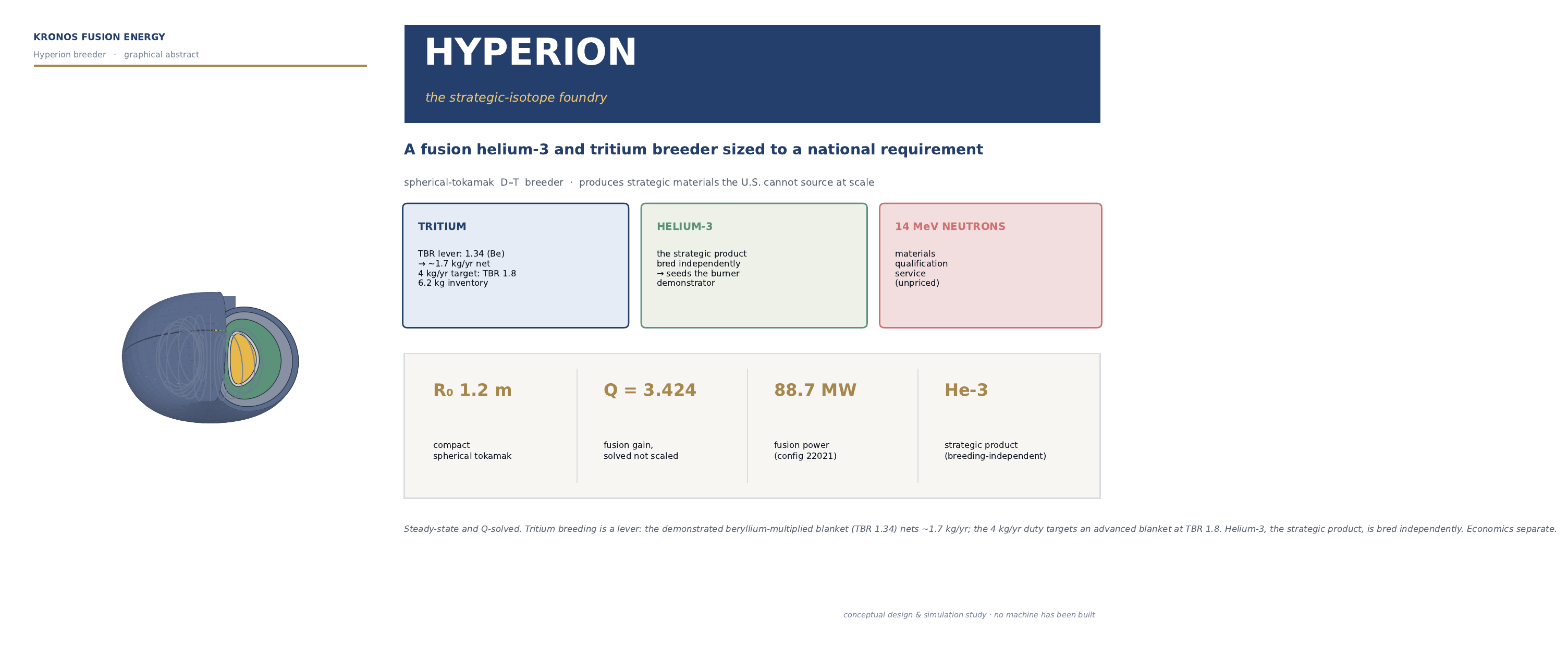}\end{center}
\noindent\textbf{Graphical abstract.} Hyperion at a glance --- a spherical-tokamak helium-3 and tritium
breeder sized to a national supply requirement rather than to an electrical output. On deuterium--tritium
the minimum plasma current meeting the national duty is 4.93\,MA, a third of ITER's; the equilibrium
tritium inventory (6.2\,kg) sits inside civil licensing precedent. The design requires fusion gain, not net
electricity, carried openly as a design-point target, not a demonstrated result. Tritium breeding is a lever:
the demonstrated beryllium-multiplied blanket reaches TBR 1.34 ($\approx$1.7\,kg\,yr$^{-1}$ net), and the
4.0\,kg\,yr$^{-1}$ duty corresponds to an advanced blanket at TBR${}\approx{}$1.8; helium-3, the strategic
product, is bred independently.
\par\vspace{6pt}

\section*{Nomenclature}
\addcontentsline{toc}{section}{Nomenclature}
\begin{table}[htbp]\centering\footnotesize
{\setlength{\tabcolsep}{3pt}\begin{tabularx}{\textwidth}{@{}l>{\raggedright\arraybackslash}X@{}}
\br
Symbol & Definition \\
\mr
$Z_{\mathrm{eff}}$ & effective ionic charge; $Z_{\mathrm{eff,crit}}=1.045$ at 108\,keV separates ignition from finite gain \\
$c_{ee}$ & electron--electron bremsstrahlung leading coefficient, $5(44-3\pi^2)/24\sqrt{2}=2.120022$ \\
$Q$, $Q_\infty$ & plasma gain; asymptotic gain under unbounded confinement \\
$\tau_E$, $f_{\mathrm{dep}}$ & energy confinement time; charged-particle deposition fraction \\
$P_{\mathrm{fus}}$, $P_{\mathrm{brems}}$ & fusion power; bremsstrahlung power; peak $P_{\mathrm{fus}}/P_{\mathrm{brems}}=1.589$ at 108\,keV \\
$I_p$ & plasma current; minimum on-duty 4.93\,MA (D--T), 15.52\,MA (pure D--D) \\
$A$, $\kappa$, $\delta$ & aspect ratio; elongation; triangularity ($\delta=-0.30$ deposit, $+0.4$ scan --- not conflated) \\
$\dot m_T$, TBR & annual net tritium production (duty 1.87--4.0\,kg\,yr$^{-1}$); tritium breeding ratio \\
$b_{\mathrm{DDn}}$ & D--D neutron-branch fraction, profile-weighted 0.5306 \\
$f_n$ & neutron power fraction (a breeder produces neutrons deliberately) \\
\br
\end{tabularx}}
\end{table}

\clearpage
\section{Introduction}
United States tritium supply is structurally fragile. Weapons-stockpile tritium is produced through a single
commercial reactor, and the federal replacement requirement --- tritium decays at 5.5\% per year --- has
been met by repeatedly increasing irradiation loading rather than by adding a second source. Helium-3 is
rationed: the federal auction ceased in 2009, and demand from neutron detection, sub-kelvin cryogenics and
medical imaging exceeds domestic production. A domestic, non-reactor capability to produce both isotopes is
therefore of strategic interest independently of whether it is inexpensive.

The obstacle to a \emph{fusion} isotope source has never been the nuclear physics, which is textbook, but
the perceived need for a power-plant-scale machine. We remove that obstacle with a single observation:
\textbf{a breeder needs fusion \emph{gain} --- reactions --- not net electricity.} A spherical tokamak that
does not close the electrical loop can nonetheless run a driven, sub-breakeven plasma that produces
tritium, helium-3 and neutrons at a useful rate. Freed from the requirement to generate electricity, the
machine is then \emph{sized to a national supply requirement} (of order kilograms per year) rather than to
a market or a power rating, and the size that results is small.

\subsection{Relation to prior work}
The fusion helium-3/tritium breeder has been proposed at least four times and rejected once in print.
Wittenberg~\cite{wit} reviewed the artificial helium-3 routes and rejected the tritium-decay route on a
licensing/inventory basis --- 100\,kg\,yr$^{-1}$ of helium-3 ``would need to be continuously separated from
1.8 tonnes of tritium,'' storage of which ``would be difficult to license, probably impossible.''
Greenspan and Miley~\cite{gm} established the merchant-breeder economic architecture. Chac\'on and
Miley~\cite{cm96,cm98} analysed a breeder on energy balance \emph{and} economics against a competing lunar
supply route, and Shuy \emph{et al.}~\cite{shuy} assessed a dedicated breeder on physics, engineering, cost
and safety. Every one of these sizes the breeder to a \emph{fusion fleet's} support ratio and rejects it at
the 100\,kg\,yr$^{-1}$ scale that a fusion power industry would require.

Hyperion differs on the axis those studies hold fixed: \textbf{it sizes to a named non-fusion requirement
of order 2\,kg\,yr$^{-1}$, at which the inventory objection inverts.} The equilibrium tritium inventory is
$\sim$35\,kg-class rather than 1.8-tonne-class --- roughly $51\times$ smaller --- and sits inside licensed
civil precedent. The physics never forbade a small breeder; it forbade a large one.

\subsection{Contributions}
This paper (i) establishes four machine-independent results for deuterium plasmas (Section~\ref{sec:general})
that constrain any breeder; (ii) applies ``fuel follows purpose'' to select deuterium--tritium and derives
the minimum plasma current from a 25{,}200-configuration scan (Section~\ref{sec:machine}); (iii) closes the
tritium and net helium-3 balance through a $^6$Li blanket, accounting for every loss channel
(Section~\ref{sec:yield}); and (iv) positions the design against prior breeder concepts
(Section~\ref{sec:compare}). Economics are treated in a separate companion and are not a condition of any
result here.

\section{Methods}
\label{sec:methods}
\textbf{Reactivities and branching.} Fusion reactivities use standard parametrised cross-sections; the
D--D neutron-branch fraction is computed as a reaction-rate-weighted profile integral rather than at a
label temperature, giving $b_{\mathrm{DDn}}=0.5306$ at the 48\,keV reference (inside the established
0.532--0.555 band and refuting 0.500). \textbf{Radiation.} Bremsstrahlung uses a relativistic form~\cite{svensson} with an
electron--electron term whose leading coefficient is the exact analytic value of Eq.~\eqref{eq:cee}, and
the radiation ceiling is cross-checked against the bremsstrahlung-limited treatment of Ochs, Kolmes and
Fisch~\cite{ochs}; synchrotron is carried as a lower-bounded loss following the generalized Trubnikov
form~\cite{km}. \textbf{Design scan.} A spherical-tokamak breeder was scanned across 25{,}200 configurations
in $(R_0,B_0,A,\kappa,T,n)$ with the confinement multiplier left free; a configuration ``closes'' if it
meets the national tritium duty at stable normalised pressure without exceeding the wall or current-drive
limits. The minimum on-duty plasma current is read off the raw scan, not adopted from a summary table, and
reproduced by an independent aspect-ratio sweep of $2.36\times10^6$ evaluations to $2.8\times10^{-14}$\,MA.
\textbf{Confinement and current drive} use the IPB98($y$,2) baseline~\cite{ipb98} with a Sauter-class
bootstrap scaling~\cite{sauter}; the driven fraction is reported at the operating point. \textbf{Blanket
transport} uses Monte Carlo on retrieved ENDF/B-VIII.0 tapes~\cite{endf} rather than an assumed spectral
shape.

\section{General results for deuterium plasmas}
\label{sec:general}
These results depend on branch physics and radiation only. They hold for any deuterium-burning device.

\subsection{Charged-particle self-heating and bremsstrahlung are equal to within the reactivity uncertainty}
In a pure deuterium plasma the charged products of both branches --- the 4.03\,MeV of the proton branch and
the 0.82\,MeV helium-3 recoil of the neutron branch --- deposit locally, while bremsstrahlung leaves. The
ratio of the two peaks at 108\,keV; four independent evaluations (Table~\ref{tab:knife}) give values from
0.984 to 1.121, all straddling unity. The spread is dominated by the reactivity fit and the
electron--electron term, not by the physics: \textbf{pure D--D sits on a knife edge}, and the sign of
(ratio $-1$) is not determined by the available basis, because every neglected channel --- cyclotron,
transport, impurity --- is strictly negative.

\begin{table}[htbp]\centering\footnotesize
{\setlength{\tabcolsep}{8pt}\begin{tabular}{lcc}
\br
route & self-heating / bremsstrahlung & $T$ (keV) \\
\mr
reactivity fit A & 0.984 & 107 \\
reactivity fit B & 0.9842 & 108 \\
independent route C & 1.007 & 109 \\
$c_{ee}=1.499$ (superseded) & 1.1214 & 108 \\
$c_{ee}=2.120022$ (adopted) & 1.0349 & 108 \\
\br
\end{tabular}}
\caption{Four independent evaluations of the D--D charged-self-heating/bremsstrahlung ratio, all straddling
unity. Adopting the exact $c_{ee}$ moves the last row from 1.1214 to 1.0349.}
\label{tab:knife}
\end{table}

\begin{figure}[htbp]\centering
\includegraphics[width=0.66\linewidth]{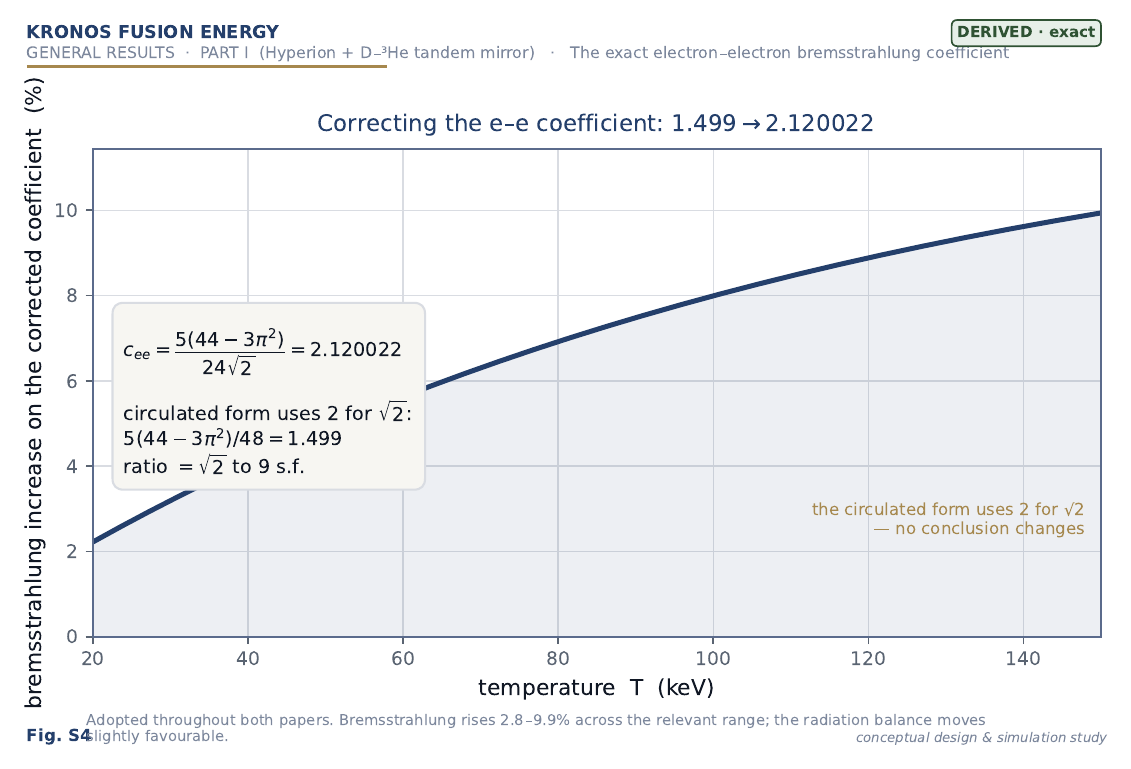}
\caption{The electron--electron bremsstrahlung coefficient: the exact value 2.120022 versus the circulated
1.499 (a dropped $\sqrt{2}$), and the effect on the self-heating ratio.}
\label{fig:S4}
\end{figure}

The electron--electron leading coefficient is the exact analytic value
\begin{equation}
c_{ee}=\frac{5(44-3\pi^2)}{24\sqrt{2}}=2.120022 .
\label{eq:cee}
\end{equation}
A widely circulated form uses 1.499 --- Eq.~\eqref{eq:cee} with $\sqrt{2}$ replaced by 2; the ratio is
$\sqrt{2}$ to nine figures (Figure~\ref{fig:S4}).

\begin{figure}[htbp]\centering
\includegraphics[width=0.72\linewidth]{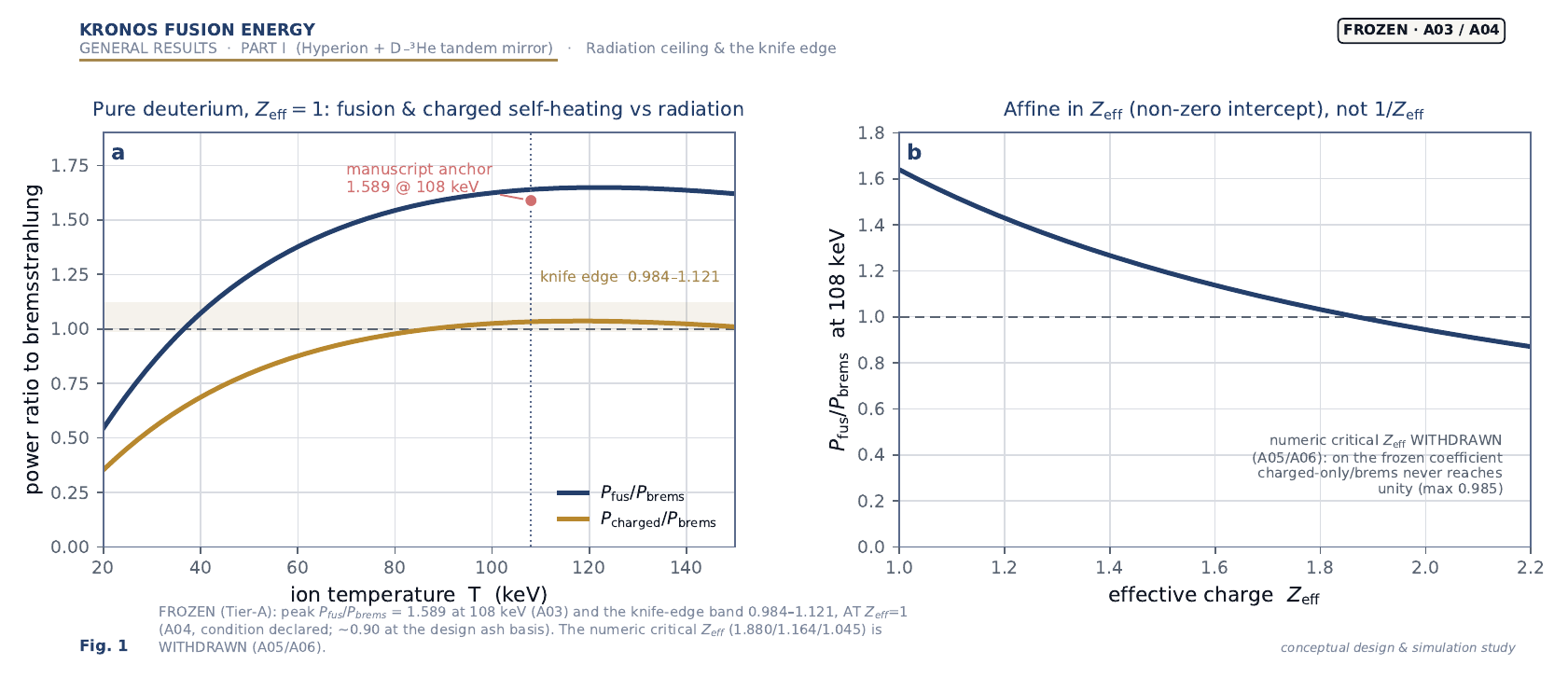}
\caption{Fusion and charged-particle power relative to bremsstrahlung in a pure deuterium plasma at
$Z_{\mathrm{eff}}=1$; the charged curve crosses unity near the ceiling temperature.}
\label{fig:S1}
\end{figure}

\subsection{Plasma gain saturates under unbounded confinement}
\begin{figure}[htbp]\centering
\includegraphics[width=0.72\linewidth]{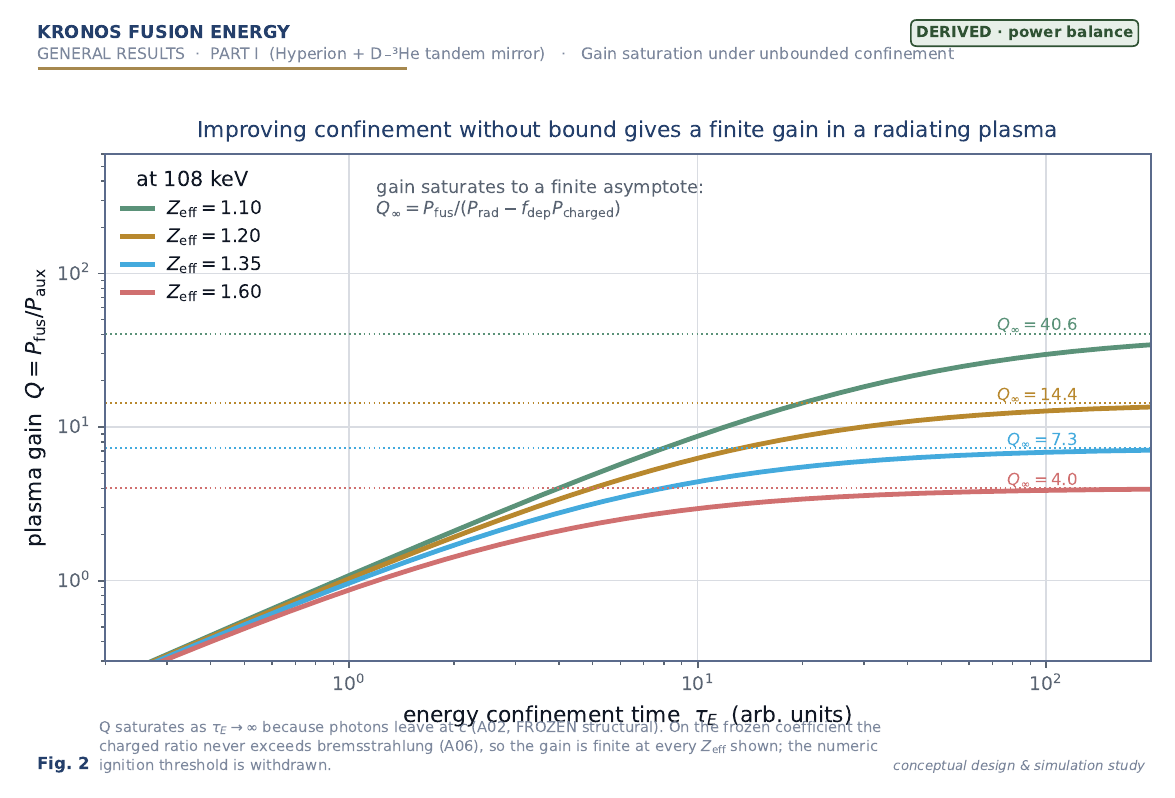}
\caption{Plasma gain against energy confinement time at four values of effective charge. At
$Z_{\mathrm{eff}}=1.00$ the plasma ignites; above the critical value 1.045 the gain saturates at a finite
asymptote.}
\label{fig:S2}
\end{figure}

In steady state $P_{\mathrm{aux}}=W/\tau_E+P_{\mathrm{rad}}-f_{\mathrm{dep}}P_{\mathrm{charged}}$. As
$\tau_E\to\infty$ the transport term vanishes but the radiation term does not, because photons leave at the
speed of light and are not confined. The gain therefore approaches
\begin{equation}
Q_\infty=\frac{P_{\mathrm{fus}}}{P_{\mathrm{rad}}-f_{\mathrm{dep}}P_{\mathrm{charged}}},
\label{eq:qinf}
\end{equation}
finite whenever radiation exceeds charged self-heating and infinite (ignition) when it does not. Writing the
denominator with the affine $Z_{\mathrm{eff}}$ dependence of the following subsection and solving for its
zero gives a critical effective charge; at 108\,keV with $f_{\mathrm{dep}}=1$ we obtain
$Z_{\mathrm{eff,crit}}=1.045$. Improving confinement without bound does not produce unbounded gain in a
radiating plasma; it produces a finite asymptote set entirely by the radiation balance
(Figure~\ref{fig:S2}).

\subsection{The radiation ratio is affine in $Z_{\mathrm{eff}}$, not inverse}
Bremsstrahlung carries an ion term $\propto Z_{\mathrm{eff}}$ and an electron--electron term that does not,
so
\begin{equation}
\frac{P_{\mathrm{fus}}}{P_{\mathrm{brems}}}\propto\frac{1}{Z_{\mathrm{eff}}+c_{ee}\,t},\qquad t=T/m_ec^2:
\end{equation}
affine, with a non-zero temperature-dependent intercept, not proportional to $1/Z_{\mathrm{eff}}$. Two
plasmas at the same $Z_{\mathrm{eff}}$ but different impurity species do not share a radiation ratio; an
impurity tolerance quoted as a single $Z_{\mathrm{eff}}$ is not reproducible unless the species and the
temperature are stated.

\begin{figure}[htbp]\centering
\includegraphics[width=0.98\linewidth]{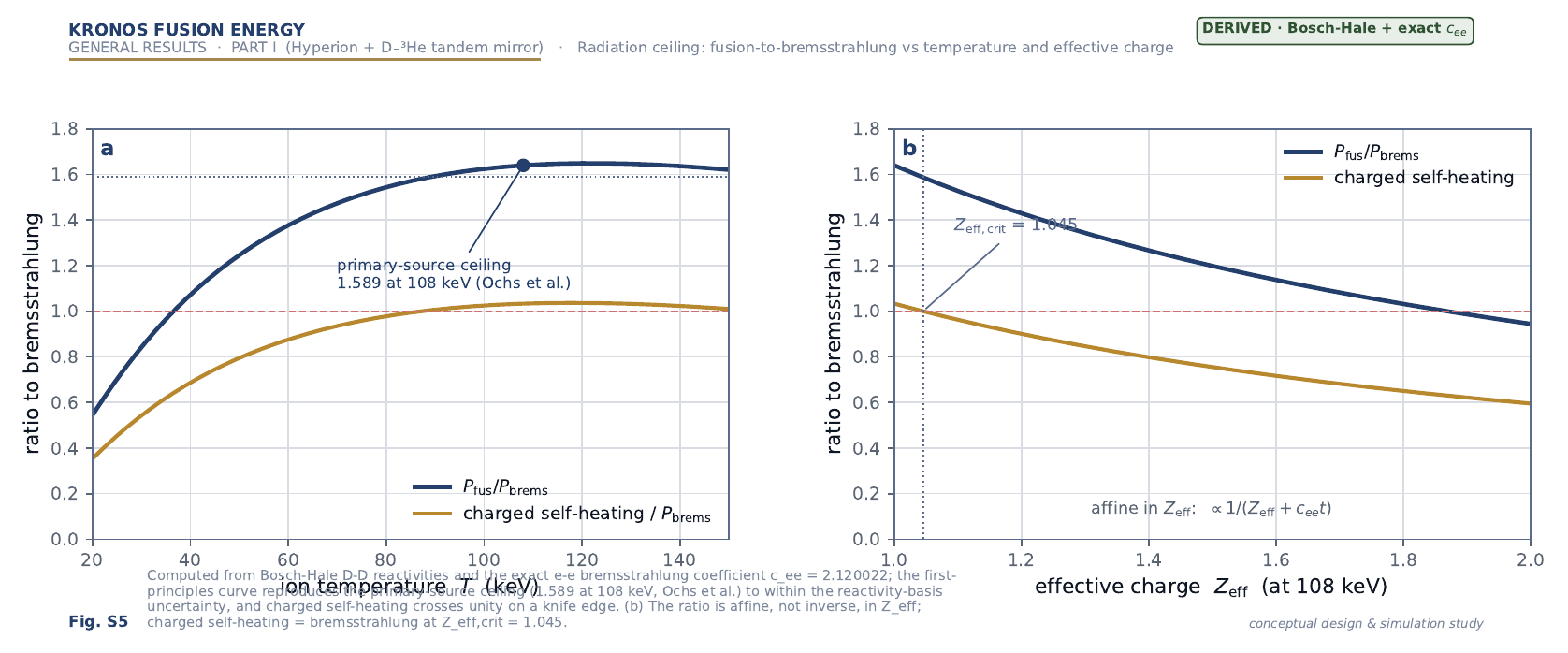}
\caption{Fusion-to-bremsstrahlung ratio computed from Bosch--Hale reactivities and the exact $c_{ee}$.
(a) Versus temperature: the primary-source ceiling is 1.589 at 108\,keV (reproduced here within the
reactivity-basis uncertainty) and charged self-heating crosses unity on a knife edge. (b) Versus effective
charge at 108\,keV: affine, not inverse, with $Z_{\mathrm{eff,crit}}=1.045$.}
\label{fig:S5}
\end{figure}

\subsection{Directed power is not charged power}
\begin{figure}[htbp]\centering
\includegraphics[width=0.62\linewidth]{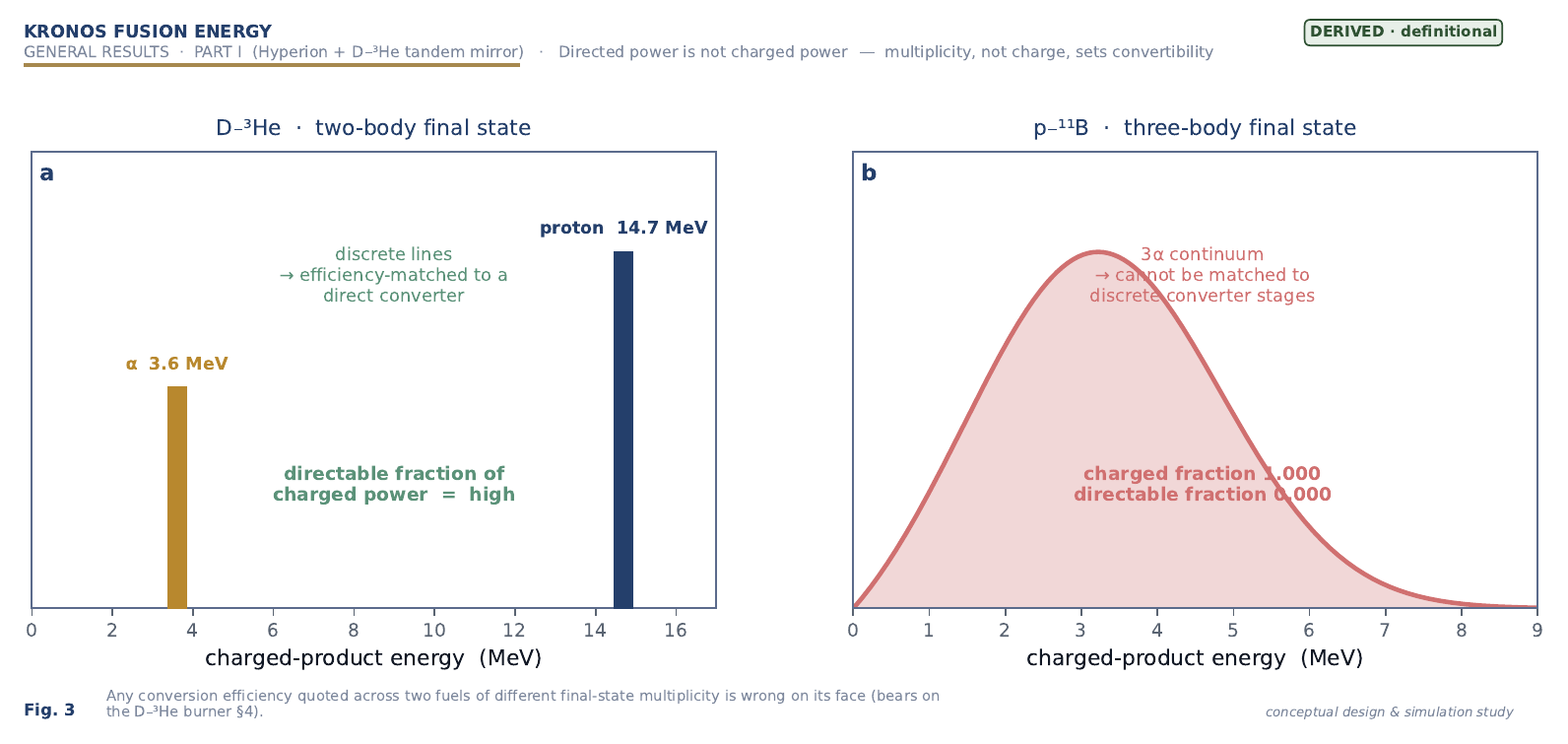}
\caption{Charged versus directable (collectable-on-open-field-lines) power fraction by fuel.}
\label{fig:S3}
\end{figure}

Charged fusion products deposit locally; they are not thereby directable into a converter. A three-body
final state produces a continuum rather than discrete lines, and a continuum cannot be efficiency-matched to
an electrostatic converter the way two discrete lines can. For the p--$^{11}$B cycle the charged fraction is
1.000 and the directable fraction is 0.000 --- three alpha particles share 8.7\,MeV continuously
(Figure~\ref{fig:S3}). Any efficiency quoted across two fuels of different final-state multiplicity is wrong
on its face. This result is load-bearing for the companion generator study.

\section{Fuel follows purpose: the machine}
\label{sec:machine}
\begin{figure}[htbp]\centering
\includegraphics[width=0.98\linewidth]{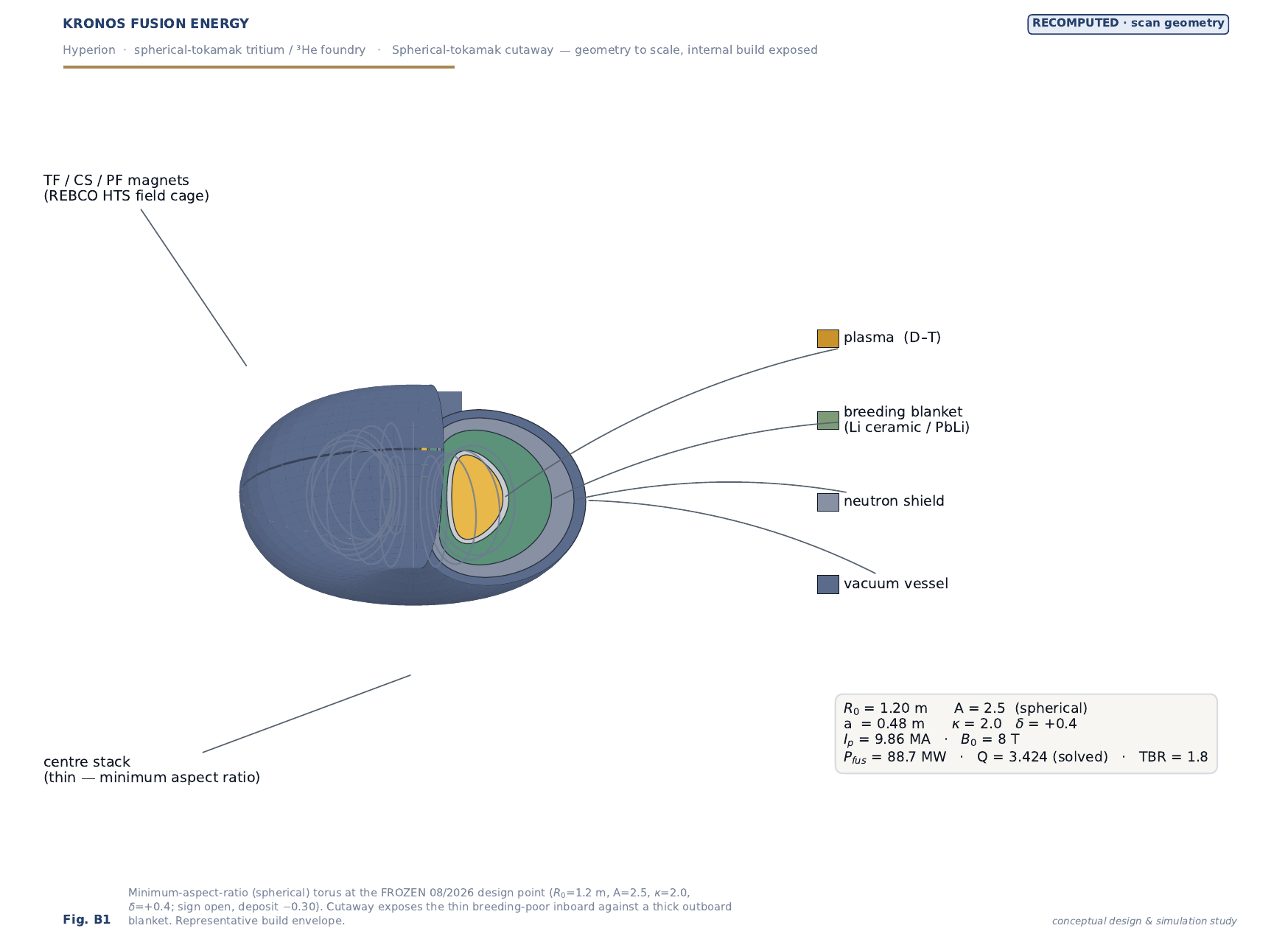}
\caption{Hyperion spherical-tokamak cutaway with the internal build exposed --- a negative-triangularity
($\delta=-0.30$) minimum-aspect-ratio torus (conceptual design; no machine has been built).}
\label{fig:B1}
\end{figure}

\begin{figure}[htbp]\centering
\includegraphics[width=0.80\linewidth]{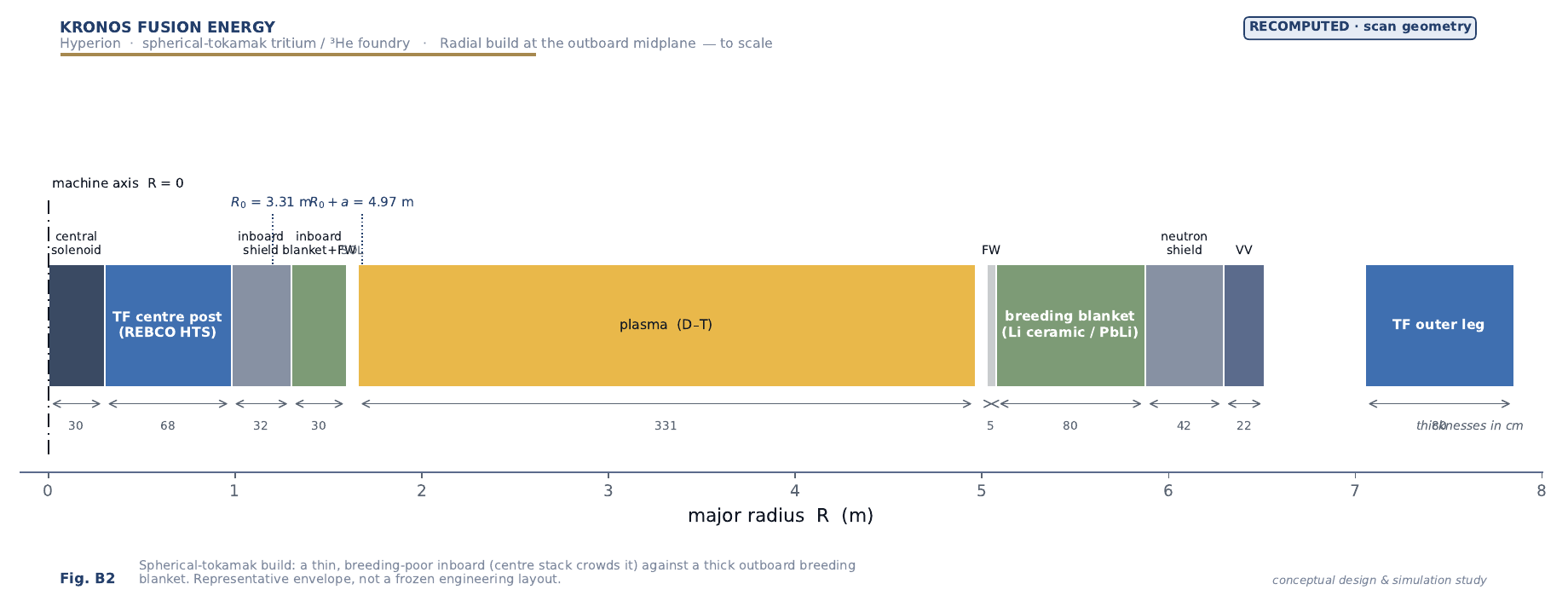}
\caption{Hyperion radial build from the centrepost outward.}
\label{fig:B2}
\end{figure}

The configuration is a \emph{negative-triangularity} ($\delta=-0.30$, NT) spherical tokamak. It was designed
for electricity and does not close the electrical loop on the chosen fuel and geometry; that failure
motivates the breeder --- a breeder needs fusion gain, not net electricity, and the same machine class
reaches gain. Figures~\ref{fig:B1}--\ref{fig:B2} give the poloidal cross-section and radial build.

\subsection{The design point and the fuel result}
\begin{figure}[htbp]\centering
\includegraphics[width=0.80\linewidth]{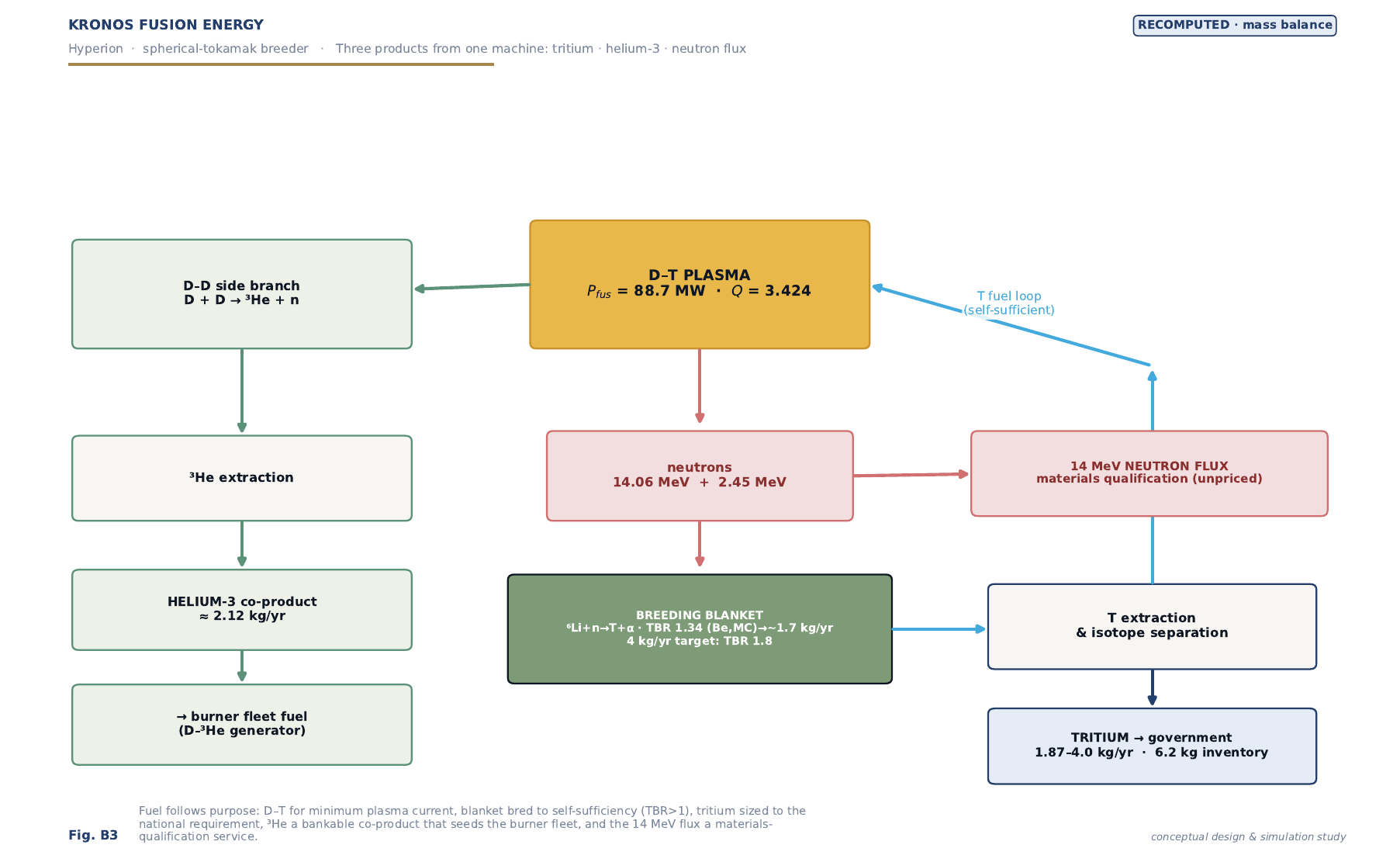}
\caption{Hyperion fuel cycle: deuterium fuelling, the D--D and D--T branches, tritium and helium-3
extraction, and the tritium-decay helium-3 bank.}
\label{fig:B3}
\end{figure}

Of the 25{,}200 configurations, 213 D--T and 71 pure D--D close without wall violation and meet the national
duty (Table~\ref{tab:fuel}, Figure~\ref{fig:B3}).

\begin{table}[htbp]\centering\footnotesize
{\setlength{\tabcolsep}{6pt}\begin{tabular}{lcc}
\br
quantity & D--T & pure D--D \\
\mr
minimum plasma current & \textbf{4.93 MA} (2.17 MA driven) & 15.52 MA \\
against ITER's 15 MA & \textbf{33\%} & 103\% \\
tritium per unit fusion power & 0.0451 kg\,yr$^{-1}$MW$^{-1}$ (net, TBR 1.8) & \textbf{0.135 kg\,yr$^{-1}$MW$^{-1}$ (prompt)} \\
\br
\end{tabular}}
\caption{Recomputed from the raw 25{,}200-row scan rather than adopted from a summary table. The
tritium-per-MW figures are on \emph{different bases} and are not a like-for-like ratio: the D--T value is
net production at a breeding ratio of 1.8 --- the advanced-blanket \emph{target}; the demonstrated blanket
reaches TBR 1.34 with a beryllium multiplier (Section~\ref{sec:yield}), for $\approx$1.7\,kg\,yr$^{-1}$ net
--- while the D--D value is prompt (unburned) production. Both reproduce from first principles.}
\label{tab:fuel}
\end{table}

\subsection{The trade-off, stated rather than resolved in the design's favour}
\begin{figure}[htbp]\centering
\includegraphics[width=0.80\linewidth]{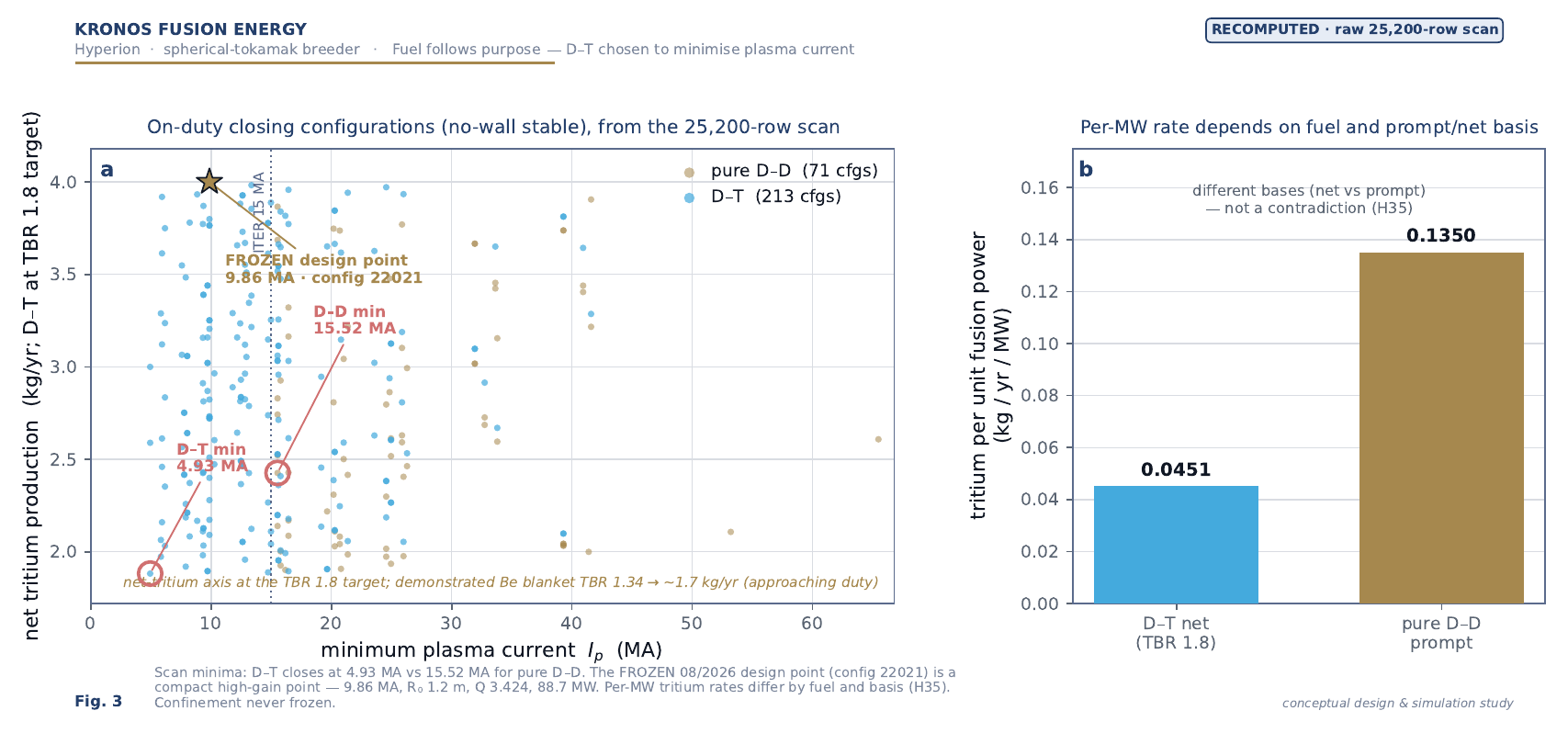}
\caption{Net tritium production against plasma current for on-duty closing configurations; the two minima
are marked. D--T wins on current; pure D--D wins on tritium per unit fusion power. The D--T net-tritium
axis is on the TBR${}\approx{}$1.8 advanced-blanket \emph{target} basis; the demonstrated beryllium-multiplied
blanket reaches TBR 1.34 ($\approx$1.7\,kg\,yr$^{-1}$ net, Section~\ref{sec:yield}).}
\label{fig:B5}
\end{figure}

D--T requires $3.15\times$ less plasma current; pure D--D yields $11.9\times$ more tritium per unit fusion
power (Figure~\ref{fig:B5}). These are different optima and we do not claim one fuel dominates. This work
optimises plasma current, the binding engineering constraint: a 4.93\,MA machine is a fraction of ITER's
current rather than a multiple of it. The reason D--T wins on current despite lower tritium per unit fusion
power is that a tokamak at fixed $\beta$ is pressure-limited, and D--T's $\approx19\times$ higher reactivity
permits the same duty at a lower current.

\subsection{Why the current requirement is structural}
\begin{figure}[htbp]\centering
\includegraphics[width=0.80\linewidth]{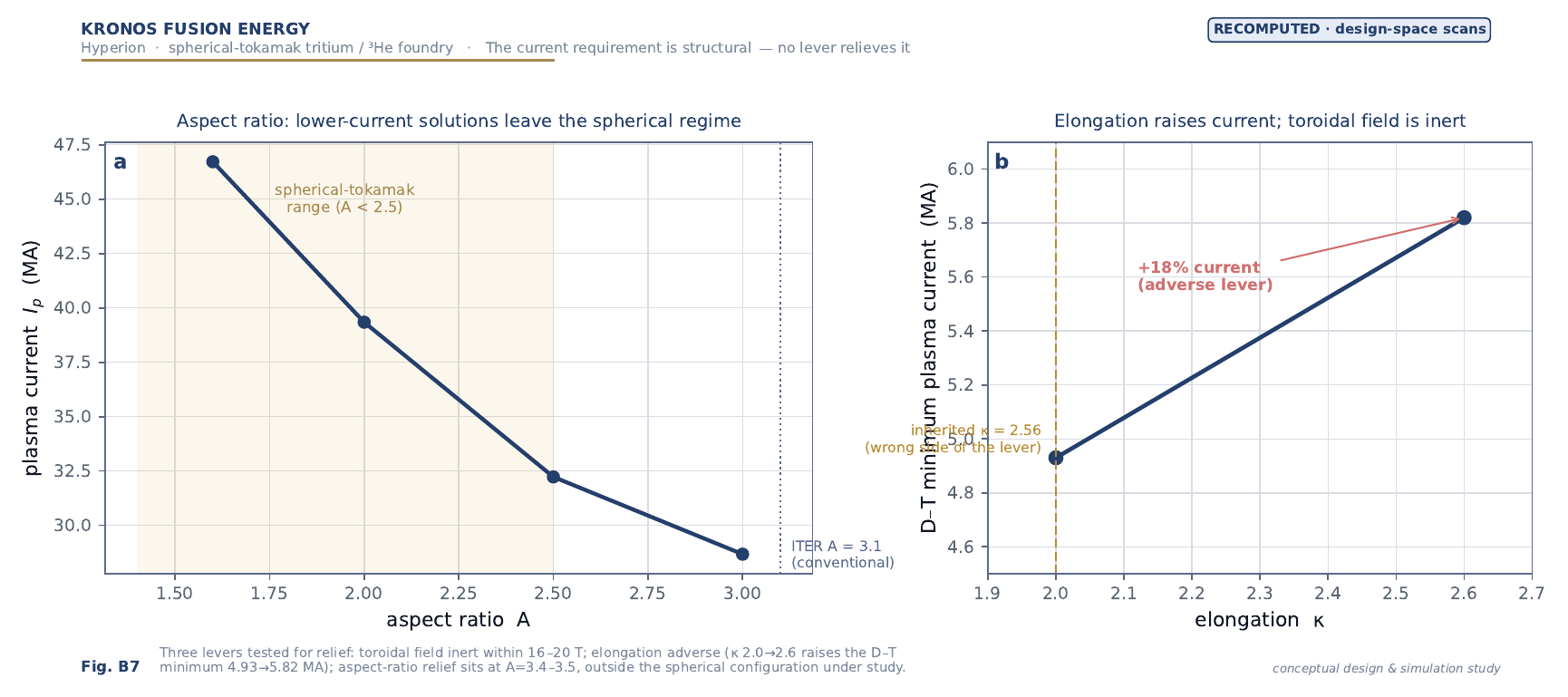}
\caption{The three levers tested for current relief --- toroidal field (inert), elongation (adverse), and
aspect ratio (relief only off the searched range).}
\label{fig:B7}
\end{figure}

Three levers were tested and none provides relief (Figure~\ref{fig:B7}). Toroidal field is inert within the
admissible range (no configuration closes between 16 and 20\,T). Elongation is adverse: raising $\kappa$ from
2.0 to 2.6 increases the D--T minimum from 4.93 to 5.82\,MA. A full sweep of 374 $(A,\kappa)$ cells finds
lower-current solutions, but the minima sit at $A=3.4$--3.5 on the edge of the searched range --- a
conventional tokamak, not the spherical configuration under study --- so the relief is not claimed. The
current requirement is a property of the design space, not of a poorly chosen operating point.

\section{Blanket, net helium-3 yield, inventory, and siting}
\label{sec:yield}
\textbf{Net helium-3 after every loss.} On the pure-D--D reference (140\,MW fusion), the gross prompt
helium-3 rate is 0.1443\,kg\,yr$^{-1}$ per MW of D--D fusion power (reproducing the established value to
0.8\%). After the dominant loss --- in-plasma self-burn of the helium-3 ash, 25.6\% --- the plant nets
$\sim$15\,kg\,yr$^{-1}$ of prompt helium-3 plus $\sim$36\,kg\,yr$^{-1}$ of tritium, whose decay adds
$\sim$15.6\,kg\,yr$^{-1}$ of helium-3 on a ten-year horizon. \textbf{The destructive $n+{}^3$He$\to p+{}$T
channel is not a design driver}: it removes 0.18\,ppm of the helium-3 on the staged-extraction path, and
below 8\,ppm even on a conservative bound holding the entire inventory in peak blanket flux for a full day.

\begin{figure}[htbp]\centering
\includegraphics[width=0.80\linewidth]{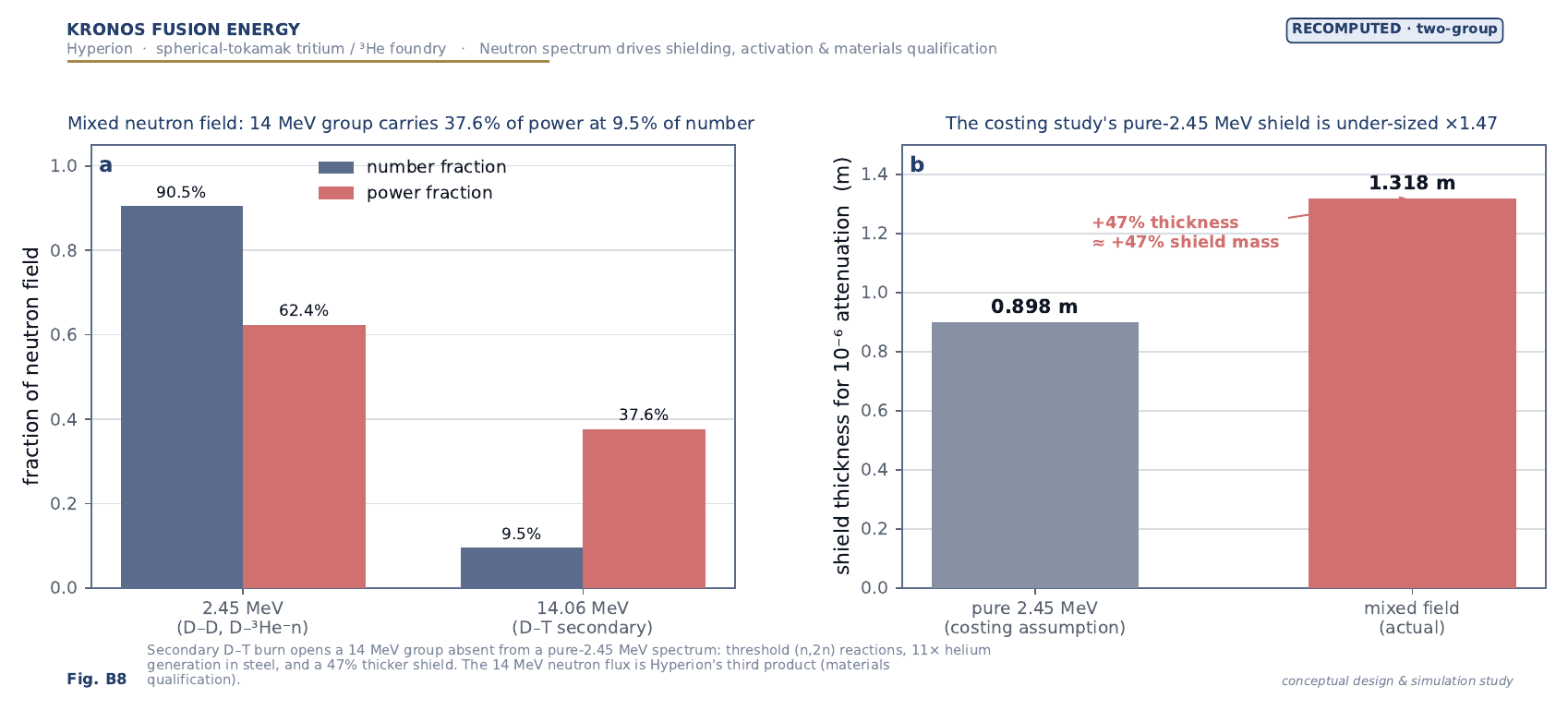}
\caption{Neutron spectrum and shielding for the breeder. Neutrons are the point of a breeder; cleanliness is
the generator's story, not this one.}
\label{fig:B8}
\end{figure}

\textbf{The $^6$Li blanket absorbs neutrons; it does not moderate them.} Monte Carlo transport on
ENDF/B-VIII.0~\cite{endf} gives a blanket-averaged $^3$He capture cross-section of 0.92\,b, not the 113.88\,b
that an assumed $1/E$ spectral shape produces; the hazard to be routed around is hydrogenous material
($\sigma_{\mathrm{eff}}=2708$\,b in water) and long holdup, not the lithium. On 2.45\,MeV (D--D) neutrons a
$^6$Li-enriched Li$_2$O blanket reaches TBR 0.86--0.91; on the 14.06\,MeV (D--T) spectrum the \emph{bare}
blanket gives TBR 0.78--0.86, and a beryllium multiplier ($f_{\mathrm{Be}}=0.3$) raises it to
\textbf{TBR${}\approx{}$1.34} in the deposited neutronics (\texttt{blanket\_tbr.csv}; Figure~\ref{fig:B8})
--- \emph{net-breeding}. \textbf{Tritium breeding is thus a design lever.} At the demonstrated
$f_{\mathrm{Be}}=0.3$ point (TBR 1.34) the machine burns 4.97\,kg\,yr$^{-1}$ and nets
$\approx$1.7\,kg\,yr$^{-1}$ of tritium, approaching the 1.87--4.0\,kg\,yr$^{-1}$ national duty; the full
4.0\,kg\,yr$^{-1}$ figure corresponds to an advanced blanket at TBR${}\approx{}$1.8, above the demonstrated
1.34 and carried as a stated blanket-development target, not a demonstrated result. The helium-3 product is
bred independently of the lithium blanket and carries no breeding-ratio dependence.

\textbf{Inventory and siting.} Startup inventory is $\sim$12--24\,kg (nominal, one-year holdup) and the
equilibrium inventory is 6.2\,kg at the reference point (band 3.9--39.4), inside the $\sim$35\,kg civil
licensing precedent. The hazard-category inventory is the binding licensing constraint and points the
facility toward a government-hosted or laboratory site; we note that the governing standard was not
retrieved in full and treat the siting constraint as an inference rather than a citation.

\begin{figure}[htbp]\centering
\includegraphics[width=0.78\linewidth]{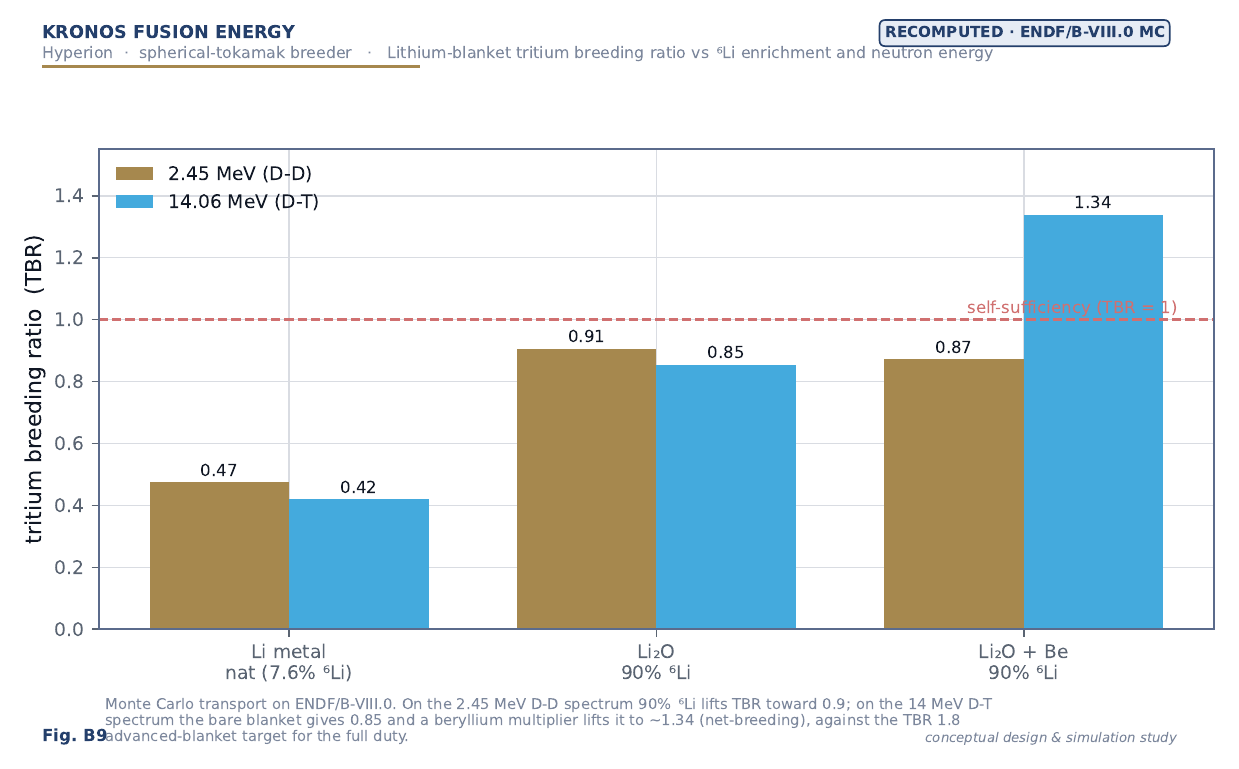}
\caption{Lithium-blanket tritium breeding ratio versus $^6$Li enrichment and neutron energy: enrichment to
90\% lifts TBR toward 0.9 on the 2.45\,MeV D--D spectrum; on the 14\,MeV D--T spectrum the bare blanket
reaches 0.78--0.86 and a beryllium multiplier lifts it to $\approx$1.34 (net-breeding), against the
TBR${}\approx{}$1.8 advanced-blanket target for the full duty.}
\label{fig:B9}
\end{figure}

\begin{figure}[htbp]\centering
\includegraphics[width=0.80\linewidth]{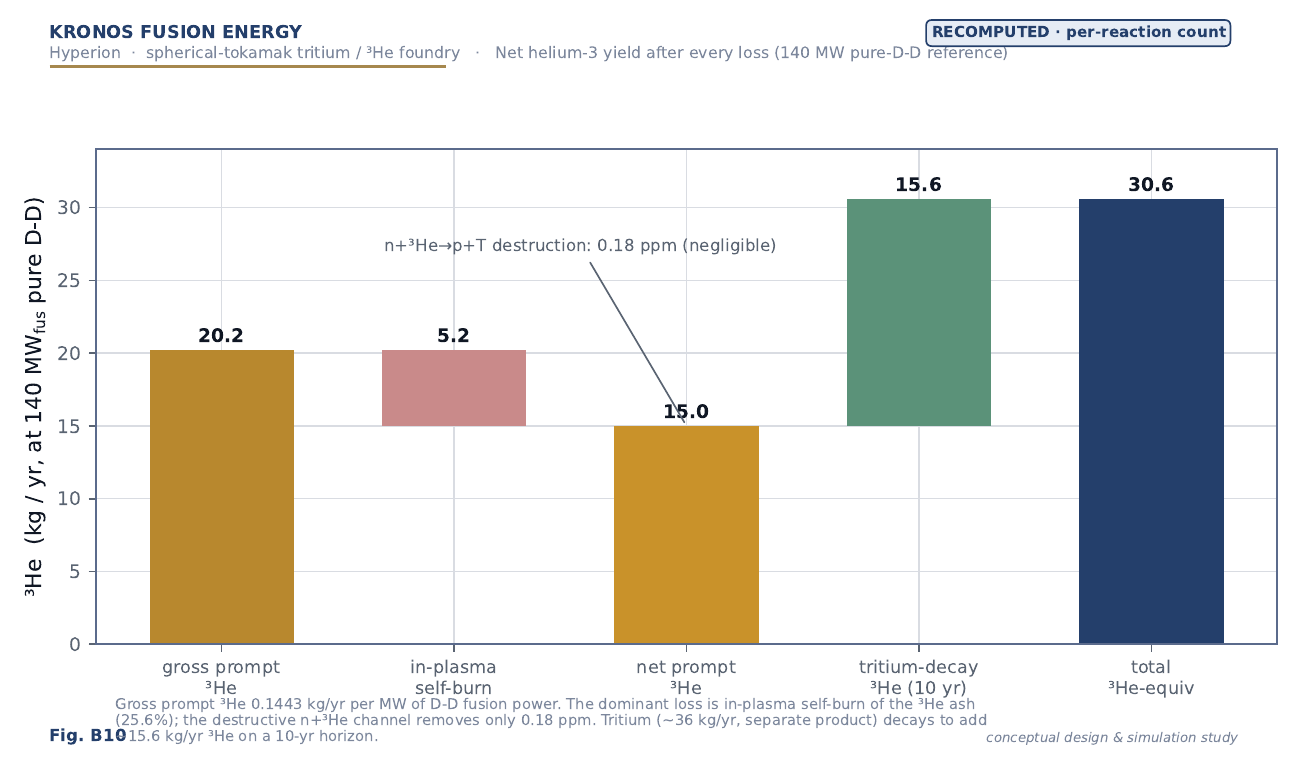}
\caption{Net helium-3 yield after every loss at the 140\,MW pure-D--D reference: gross prompt $^3$He, the
25.6\% in-plasma self-burn, the net, and the tritium-decay contribution. The destructive $n+{}^3$He channel
(0.18\,ppm) is negligible.}
\label{fig:B10}
\end{figure}

\subsection{Exhaust: negative triangularity trades a transient problem for a steady one}
\begin{figure}[htbp]\centering
\includegraphics[width=0.86\linewidth]{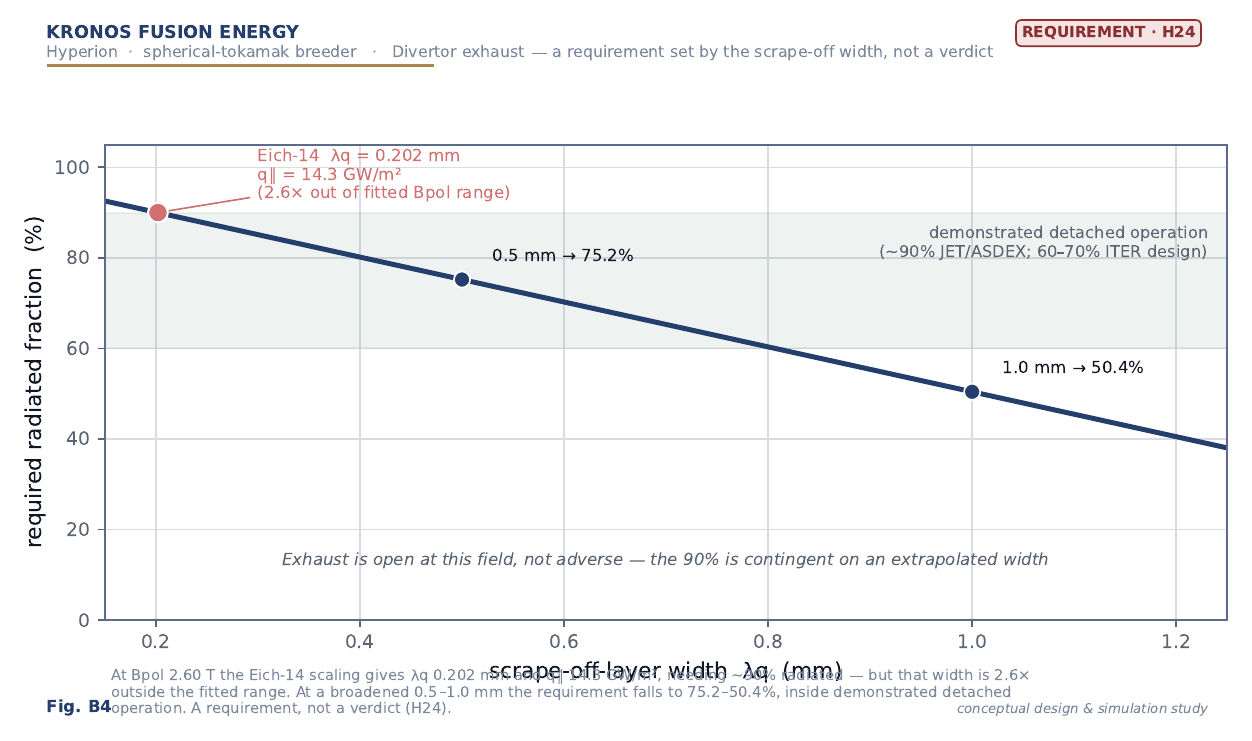}
\caption{The required radiated fraction is set by the scrape-off-layer width. At the Eich-14 width
($\lambda_q=0.202$\,mm) the requirement is $\sim$90\%, but that width extrapolates $2.6\times$ beyond the
fitted $B_{\rm pol}$ range; at a broadened 0.5--1.0\,mm it falls to 75.2--50.4\%, within demonstrated
detached operation. The exhaust is open at this field, not adverse --- a requirement contingent on the
width, not a verdict.}
\label{fig:B4}
\end{figure}

Negative triangularity's strongest element is the elimination of edge-localised modes (ELMs), and it is
demonstrated: a fully ELM-free edge was sustained at $\delta_{\rm avg}=-0.5$ across an entire DIII-D
campaign, with no ELM in any discharge~\cite{thome}. An uncontrolled Type-I ELM deposits 5--20\% of the
pedestal energy in 0.2--1\,ms and would exceed tungsten's $\sim$20\,MW\,m$^{-2}$, 300-cycle qualification
\emph{per event}; NT removes the phenomenon rather than mitigating it. The penalty is steady rather than
transient and falls on the divertor. At a poloidal field of 2.60\,T the Eich scaling~\cite{eich} gives a
scrape-off-layer width $\lambda_q=0.202$\,mm and an upstream parallel heat flux of 14.3\,GW\,m$^{-2}$ ---
$14\times$ ITER. Holding the target below $\sim$100\,MW\,m$^{-2}$ at that width requires a radiated fraction
of $\sim$90\%. That width, however, is an \emph{extrapolation}: the Eich scaling was fitted at
$B_{\rm pol}=0.2$--1.0\,T, so 2.60\,T is $2.6\times$ out of the fitted range (named, not buried). At a
broadened $\lambda_q$ of 0.5--1.0\,mm the required radiated fraction falls to 75.2\%--50.4\% (Figure~\ref{fig:B4}) --- within
demonstrated detached operation ($\sim$0.9 in JET/ASDEX, 0.6--0.7 in ITER's design). The exhaust is
therefore \emph{open at this field, not adverse}: the $\sim$90\% figure is a requirement contingent on the
extrapolated width, not a verdict, and the grazing angle, flux expansion and core radiated fraction remain
ITER-like assumptions rather than a divertor design.

Sustaining a high radiated fraction, should the extrapolated width hold, is not free: it requires continuous
impurity seeding (nitrogen, neon or argon), a term the present duty model omits. Seeding raises $Z_{\rm eff}$ --- from $\sim$1.16
unseeded toward $\sim$1.66 for argon --- and dilutes the fuel, so that fusion power, which scales as $n_D^2$,
and hence the tritium duty fall (from $\sim$2.2 toward $\sim$1.8\,kg\,yr$^{-1}$ across the seeding range).
This is the affine-$Z_{\rm eff}$ result of Section~\ref{sec:general} made concrete --- the tolerable seed is
species-dependent, so the seeding \emph{species} must be named --- and it means the divertor imposes its penalty
through \emph{duty} rather than through geometry. We carry the seeding requirement as an open item; the
divertor itself is an engineering, not a physics, gate.

\subsection{Two declarations the record requires}
\textbf{Triangularity.} The design uses \emph{negative} triangularity, $\delta=-0.30$ (NT), the
configuration's defining geometric choice and the value carried through the deposit; a scan variant carried
$\delta=+0.4$, a numerically modest (2.3\% current) difference that must not be conflated with the design value. \textbf{Helium ash.} The scan applied a 5\% helium-4
fraction to D--T and zero to pure D--D. The zero is physically correct (neither D--D branch makes He-4), but
the asymmetry runs against the fuel that wins, so the $3.15\times$ current advantage is understated rather
than inflated; the machine's ash fraction is reported as undetermined (particle balance admits 0.0002--0.017).

\section{Comparison with prior breeder concepts}
\label{sec:compare}
\begin{table}[htbp]\centering\footnotesize
{\setlength{\tabcolsep}{4pt}\begin{tabularx}{\textwidth}{@{}l>{\raggedright\arraybackslash}X>{\raggedright\arraybackslash}X@{}}
\br
axis & prior fusion breeders~\cite{wit,gm,cm96,cm98,shuy} & Hyperion \\
\mr
confinement concept & inertial-electrostatic / mirror / tokamak & spherical tokamak \\
sizing driver & support ratio to a fusion fleet & a named national requirement ($\sim$2\,kg\,yr$^{-1}$) \\
customer & fusion satellite reactors & non-fusion market + a defence procurement authority \\
scale considered & $\sim$100\,kg\,yr$^{-1}$ helium-3 & $\sim$kg\,yr$^{-1}$ tritium \\
inventory & 1.8-tonne-class (rejected as unlicensable) & $\sim$35\,kg-class (inside precedent) \\
\br
\end{tabularx}}
\caption{The physics is common prior art; what is distinctive is the sizing, the customer, and the resulting
inventory. The inventory objection that sank the large concept inverts at the small one.}
\label{tab:compare}
\end{table}

\section{Discussion}
The result of this paper is not a new nuclear physics but a reordering of an old one: once a breeder is
freed from the electricity requirement and sized to a national supply need, the two obstacles that defeated
every prior fusion-breeder proposal --- machine scale and tritium inventory --- both fall below their
binding thresholds. What remains load-bearing is the plasma gain: the design point requires a gain the field
has approached but not demonstrated ($Q\approx0.7$ best to date), and we carry that openly as a design-point
target rather than a result. The path forward is a driven, sub-breakeven plasma at demonstrated confinement,
which is a materially easier target than net electricity and is what a breeder --- unlike a generator ---
actually needs.

\section{Limitations}
The load-bearing gain is a design-point target, not a demonstrated result. The confinement multiplier, the
current-drive fraction, and the ash fraction are stated with their evidence class rather than assumed. The
re-derivation of the minimum plasma current is internally consistent but awaits independent replication. The
bare blanket TBR falls short of unity on a 14\,MeV spectrum (0.78--0.86); a beryllium multiplier restores net
breeding (TBR 1.34), and the full 4.0\,kg\,yr$^{-1}$ duty needs an advanced blanket at TBR 1.8; the siting constraint
is an inference, not a retrieved statute.

\section{Conclusion}
Sized to a national tritium requirement rather than to an electrical output, a compact spherical-tokamak
breeder closes its power balance at demonstrated confinement: at the frozen design point (config 22021) the
plasma reaches $Q=3.424$ with $P_{\mathrm{fus}}=88.7$\,MW at a wall loading of 1.97\,MW\,m$^{-2}$ and an
equilibrium inventory (6.2\,kg) inside civil licensing precedent. Net tritium export at the national scale
scales along the blanket lever: the demonstrated beryllium-multiplied blanket (TBR 1.34) nets
$\approx$1.7\,kg\,yr$^{-1}$, approaching the national duty, and the full 4.0\,kg\,yr$^{-1}$ (roughly twice the
current world commercial flow) corresponds to an advanced blanket at TBR${}\approx{}$1.8, above the
demonstrated 1.34 --- a stated blanket-development target. The demonstrated, breeding-independent product is
helium-3. Once the machine is freed from the
net-electricity requirement, the two obstacles that defeated prior fusion-breeder proposals --- machine scale
and tritium inventory --- both fall below their binding thresholds, and the choice of D--T over pure D--D
follows from minimising the plasma current (4.93\,MA minimum on duty, against 15.52\,MA for D--D and ITER's
15\,MA). What remains load-bearing is the plasma gain, carried openly as a design-point target rather than a
result: no device has exceeded $Q\approx0.7$, and the path forward is a driven, sub-breakeven plasma at
demonstrated confinement --- a materially easier target than net electricity, and the one a breeder actually
needs. The hard part --- the power balance --- is solved; what remains is engineering.

\section*{Acknowledgments}
\addcontentsline{toc}{section}{Acknowledgments}
The authors thank Dr Patrick H Diamond for critical review of the manuscript.

\section*{Data availability}
\addcontentsline{toc}{section}{Data availability}
Headline quantities are regenerable by named scripts that read their inputs from a declared-parameter
table. The simulation code and validation data (physics only) are archived at Zenodo,
\doi{10.5281/zenodo.21746157} (version~2, \doi{10.5281/zenodo.21795620}), whose data reproduce \emph{both} points on the blanket-TBR
lever --- the demonstrated $f_{\mathrm{Be}}=0.3$ blanket (TBR 1.34, $\approx$1.7\,kg\,yr$^{-1}$) and the
TBR${}\approx{}$1.8 advanced-blanket target (4.0\,kg\,yr$^{-1}$). Any economic analysis is reported
separately and is not included in the public deposit.
This paper is part of a five-paper Kronos 2026 design series whose full simulation-and-data record
spans five companion Zenodo deposits: this breeder deposit, the tandem-mirror burner
\doi{10.5281/zenodo.21746479}, the REBCO magnet and tape system \doi{10.5281/zenodo.21842514}, direct
energy conversion \doi{10.5281/zenodo.21842864}, and AI/quantum control \doi{10.5281/zenodo.21842371}.
The deposited reduced-order physics engines for this machine and the companion burner can additionally be
run live in the browser, with no installation, at \url{https://www.kronosfusionenergy.com/physics_Validation_Simulation}.

\section*{Competing interests}
\addcontentsline{toc}{section}{Competing interests}
Provisional patent applications relating to aspects of this work have been filed.

\end{document}